\documentclass{article}
\usepackage[a4paper, total={6in, 9in}, left=1in, right=1in, top=1.2in, bottom=1.2in]{geometry}
\usepackage{graphicx} 
\usepackage{lineno}
\usepackage{multicol}
\usepackage{amsmath}
\usepackage{amssymb}
\usepackage{xcolor}
\usepackage[hidelinks]{hyperref}
\usepackage{indentfirst}
\usepackage{parskip}
\usepackage{biblatex}
\usepackage{caption}
\DeclareCaptionType{extfig}[Extended Fig.][List of Extended Figures]

\newcounter{extfigure}

\newenvironment{extfigure}
{
\refstepcounter{extfigure}

\begin{figure}
}
{
\end{figure}
}

\title{Measurement-Driven Acoustic Holography via Virtual-Plane Transmission Mapping}
\author{ Fei Huang$^{1,2,*}$, Hongyi Chen$^{1,2,}$\thanks{Current affiliation: School of Science and Engineering, The Chinese University of Hong Kong (Shenzhen), Shenzhen, China.}, Ryuji Hirayama$^{1,2}$\\[1em] {\small $^1$ Department of Computer Science, University College London, London, UK}\\ {\small $^2$ AcoustoFab Ltd, London, UK}\\[0.5em] {\small $^*$ Corresponding author: \href{mailto:fei.huang.18@ucl.ac.uk}{fei.huang.18@ucl.ac.uk}} }
\date{}

\begin{document}

\maketitle

\section*{Abstract}

Phased arrays of acoustic transducers enable dynamic control of sound fields, allowing the manipulation and levitation of diverse materials including solids, liquids, and powders. 
However, model-based approaches often fail in practice because forward models cannot fully capture hardware imperfections or scattering from unknown objects within the working volume. 
Here, we present a measurement-driven acoustic holography framework that reconstructs the transmission model via a virtual-plane mapping. 
Our approach records the acoustic wave on a  virtual plane and solves the transducer-to-plane transmission matrix once per setup, implicitly capturing both direct and scattered contributions.
The plane-to-point matrix is then computed in real time according to the target locations, enabling flexible construction of the forward model without explicit environmental modelling. 
This formulation eliminates the need to characterise the full volume while maintaining accurate sound-field synthesis. 
We demonstrate that the method enables reliable acoustic trapping and manipulation across a range of complex scenarios, including structured labware, irregular multi-material objects, and porous absorbers.
The proposed approach achieves closer agreement between synthesised and measured fields compared to model-based methods, and supports dynamic droplet handling and manipulation.
More broadly, the framework provides a practical route to acoustic field control in realistic and uncharacterised environments.

\section*{Introduction}

Phased arrays of ultrasound transducers (PAT) can synthesise acoustic fields that levitate and manipulate small objects, including solids, liquids, and powders, in mid-air without physical contact \cite{Andrade2020}.
Because acoustic radiation forces are generated remotely, the same hardware can handle a wide range of materials and geometries, enabling applications from mid-air displays \cite{Hirayama2019, Fushimi2019, Morales2019, Ochiai2014} to high-speed object sorting \cite{Hardwick2025}, interactive systems \cite{MontanoMurillo2023,Gao2023}, and contactless fabrication and assembly \cite{Ezcurdia2022}.
Acoustic levitation has also found increasing use in biological \cite{Boudreaux2025} and manufacturing contexts, including in situ and substrate-agnostic processes \cite{Chen2024}.

A central requirement of acoustic levitation is an accurate transmission matrix that maps phases and amplitudes of each transducer to the resulting acoustic pressure at target locations.
Transmission-matrix formulations have a long history in wave control and imaging, particularly in optics and ultrasound, where they are used to focus waves through complex media or reconstruct spatial structure.
For example, in optics, transmission matrices support wavefront shaping in strongly scattering environments and are typically estimated using interferometric phase measurement and controlled illumination \cite{Goodman1969}.
In ultrasound, a transmission matrix can links array elements to spatial locations to enable three-dimensional scene reconstruction, through requires dense sampling and inversion over a volume \cite{Bureau2023}.
In the sense of acoustic levitation, the media, scatters and targets of wave transmission is not as complex as examples we mentioned above. In the default setup, the acoustic wave will transport in the air for a known distance, with or without determined environmental scatters. 
In a typical acoustic holography pipeline, the transmission matrix is first defined, and then the transducer activations are obtained by solving an inverse problem for a desired target field. 
The resulting activations determine the emitted ultrasound wavefront and hence the formation of acoustic traps at target locations \cite{Ibanez2010}.
%
This can be formulated as a linear system:
\begin{equation}
    \eta = \boldsymbol{\mathit{E}}\tau,
    \label{eqn:generalequation}
\end{equation}
where $\boldsymbol{\mathit{E}}\in \mathbb{C}^{P \times T}$ is the transmission matrix mapping transducer activations $\tau \in \mathbb{C}^T$ to acoustic pressures $\eta \in \mathbb{C}^P$ at $P$ control points.
Most existing work for solving acoustic holography for levitation constructs the transmission matrix from computational radiation models such as the widely used piston model \cite{Marzo2015, Andrade2018, Plasencia2020}. We refer this kind of approach as model-driven approaches.

Model-driven approaches depend on theoretical knowledge of array responses and the acoustic scene, including transducer phase and amplitude characterisation, precise array geometry, and sufficient information about nearby reflecting and scattering structures.
The transmission matrix $\boldsymbol{\mathit{E}}$ in Eqn.~\ref{eqn:generalequation} is expected to represent the sound transportation accurately, including both incident contribution from transducers and scattering effects caused by environmental objects \cite{Andrade2011}.
However, experimental studies show that realistic deviations in transducer response, geometric tolerances, medium inhomogeneity, and unmodelled scatterers yield systematic differences between simulated and realised fields, which reduces the correctness of the transmission matrix \cite{Fushimi2024}.
Inaccuracies in the transmission matrix directly translate into incorrect pressure gradients and radiation forces, which manifests as weaker traps, spatial offsets, or failure of levitation.
Furthermore, for practical deployment in laboratories and manufacturing settings, acoustic levitation must operate in workspaces that contain nearby structures such as well plates, fixtures, and partially fabricated parts. Once the sound reflection from environmental scatters is modelled with error, trapping stability and placement accuracy will be affected. 
In another user case, transducer responses and meshes of environmental scatters are fully known, $\boldsymbol{\mathit{E}}$ can be computed using the model-driven Boundary Element Methods (BEM) \cite{Hirayama2022, Inoue2019}. 
However, the method may fail when the environment contains unknown scatterers or when transducers exhibit non-ideal responses.

Limitations in current model-driven approaches have motivated research in acoustic holography incorporates real measurements into field synthesis to correct the model.
Digital-twin optimisation \cite{Fushimi2024} and thermal-camera-in-the-loop measurement \cite{Morgan2025} reduce discrepancies between simulation and experiment by correcting a computed hologram using experimental feedback, so the control loop remains coupled to a computational model and does not explicitly capture scene-dependent scattering from unknown objects.
Wave-momentum shaping \cite{Orazbayev2024} relies on using the phased array for both emission and sensing and on allocating time for sensing to move objects.
This strategy is compatible with scenarios where the manipulated object can remain stable while standing alone. For acoustic levitation, the continuous emission is required to maintain the levitated object in the mid-air. It is not applicable to alternatively switch between emitting and measuring in acoustic levitation.
A brute-force alternative is to measure $\boldsymbol{\mathit{E}}$ directly by activating each transducer individually and sampling the pressure at all control points. 
This approach is impractical because control points are often undefined in advance, requiring exhaustive volumetric scanning that would take days.

\begin{figure*}[t!]
    \centering
    \includegraphics[width=0.98\textwidth]{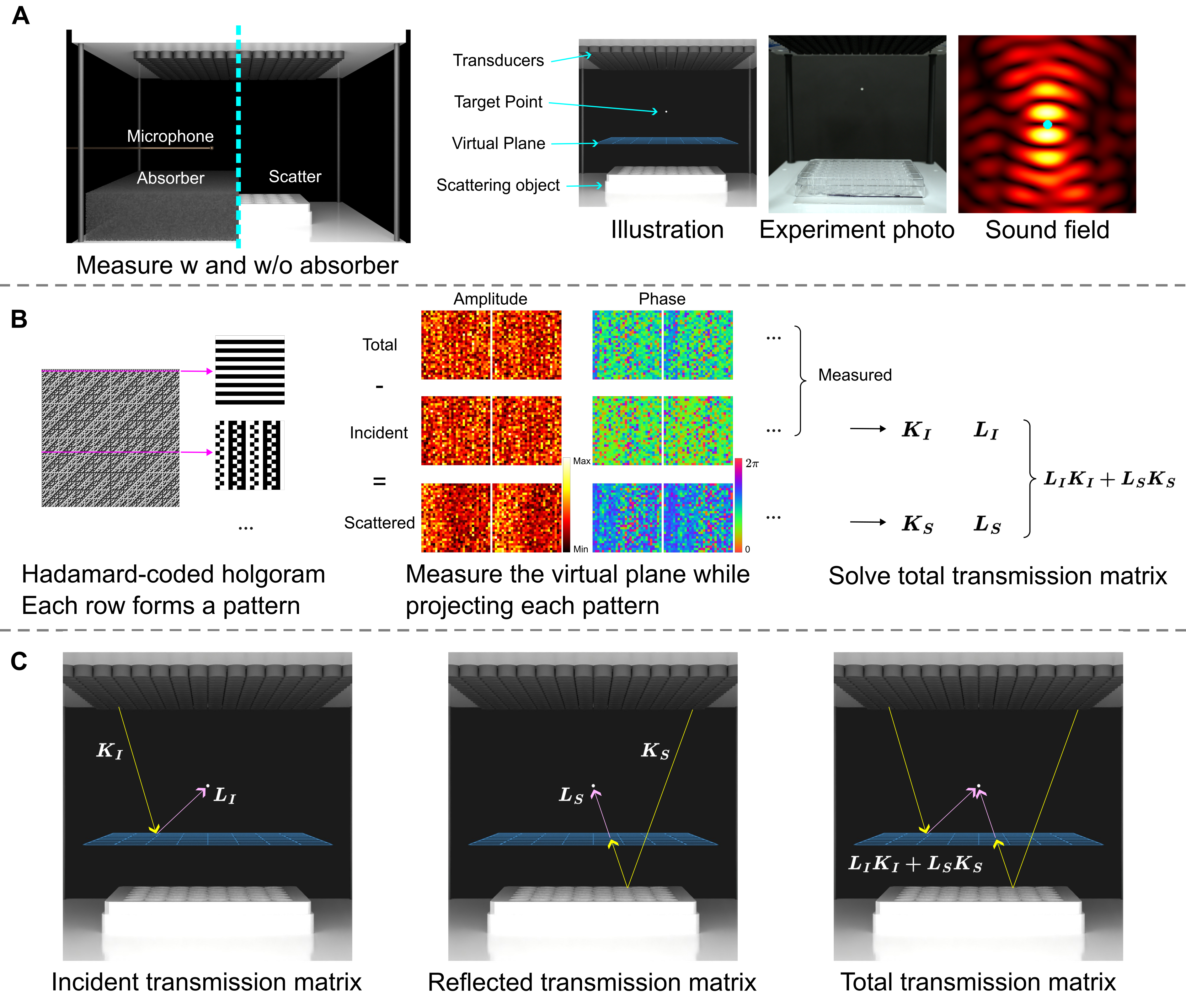}

    \caption{Overview of the experimental setup and the fundamental concepts of the measurement-driven approach. (A) Left: Rendered illustration to show the measuring step of our method. Right: Rendered illustration, experiment photo and sound field from real experiment to show the levitation. (B) Steps of get the transmission matrix from measurement. Left: the Hadamard coded hologram created a series of patterns and delivered by the PAT board. Middle: The corresponding measurement result (both incident and scattered) of patterns. Right: Solve the measurement result and the pattern to obtain the transmission matrix from transducers to target point. (C) Visual representation shows the formulation of our transmission matrix. Directional vectors indicating the mapping of complex pressure between components. }
    \label{fig:introduction}
\end{figure*}

Inspired by the wave-momentum shaping and the brute-force measurement, we use a more efficient measurement-based method, which is able to capture the transducers and environment features, and be represented in the transmission matrix for levitation.
To the best of our knowledge, we introduce the first approach for manipulating small particles in real time by acoustic radiation force without either sound producing model or real-time feedback. Instead, we propose a measurement-driven method which encodes the sound transmission matrix by both pre-measuring a virtual plane in the sound field and computing in real-time. 
Our key idea is to decompose the transmission matrix from PAT to target positions in the sound field into two matrices, a transducer-to-plane matrix and a plane-to-point matrix. 
To gain the first matrix, we define a virtual plane within the sound field and measure the acoustic pressure on this plane using a microphone mounted on a 3D scanning system (see Fig.~\ref{fig:introduction}A). 
The measured acoustic pressure is generated by a group of predefined patterns. We can solve the transducer-to-plane matrix from that. 
During real-time manipulation, the overall transmission matrix is obtained by computing the product of the precomputed transducer-to-plane transformation matrix and the plane-to-point transformation matrix derived in real time (see Fig.~\ref{fig:introduction}B). 
For setup with scatters, we repeat the process twice, one for capturing the total matrix for incident acoustic wave, another one for capture which for the wave reflected by scatters (see Fig.~\ref{fig:introduction}C). 
Noted our transducer-to-plane matrix is reusable and setup-dependent. 
The measurement captures both direct radiation, the effective contribution of scattering and reflections from environmental scatters, without explicit including geometric models of those structures in the computation.
This method can serve as a powerful foundation for accurate sound-field control in complex environments, which is central to scalable droplet handling, contactless assembly, and in situ manufacturing workflows.

\section*{Measurement-Driven Transmission Matrix}

Different from the previous work we mentioned before, our method does not require any extra information about the setup and environment.
Our total transmission matrix does not depend on the mesh and material of scattering objects, transducer's radius and reference pressure, which maximize the flexibility and reduce differences between experimental and simulated result caused by the hardware error. 
Benefit from which, this measurement-driven method can be simply generalised to other setups from single PAT setup (e.g. in Fig.~\ref{fig:result}A) for creating acoustic focal points to top-PAT-bottom-PAT levitation setup (e.g. in Fig.~\ref{fig:result}E).  
As the advantage of our approach is to encode both PAT and environmental scatters information for sound transportation, our mainly target using scenario is in the top-PAT-bot-Scatter setup (e.g. in Fig.~\ref{fig:result}B, C, D) as in \cite{Hirayama2022}. 
In this section, we are going to explain the calculation of total transmission matrix based on a top-PAT-bot-Scatter setup. 
We will also briefly discuss how to explain our method to other setup in the end of this section.

The key concept of our method is to introduce a virtual acoustic plane in the sound field, acting as a measurement target and enabling a factorization. 
The virtual plane is placed between the PAT and scatters, parallel to the PAT. It is discretized into $V$ elements.
We separate the transmission matrix from transducers to target control points into two parts, divided by the virtual plane. 
The first transmission matrix captures the sound transportation from transducers to the virtual plane. We define it as the transducer-to-plane matrix, represented by $\boldsymbol{\mathit{K}}$.
The transducer-to-plane matrix is setup depended. We only need to measure and calculate it once per setup.
The second transmission matrix capture the sound transportation from the virtual plane to control points. We define it as the plane-to-point matrix matrix, represented by $\boldsymbol{\mathit{L}}$.
The plane-to-point matrix is calculated in the real-time operation of levitating.
The transmission matrix from transducer to target will be the product of $\boldsymbol{\mathit{K}}$ and $\boldsymbol{\mathit{L}}$, as in the first two sub figures of Fig.~\ref{fig:introduction}C.

For the top-PAT-bot-Scatter setup in Fig.~\ref{fig:introduction}C, the acoustic pressure at the target control point comes from two different sources.
One is the incident contribution from transducer to control point directly. The other one is the scattered contribution from the scattering object placing in the sound field. 
For each contribution source, there will be a unique pair of $\boldsymbol{\mathit{K}}$ and $\boldsymbol{\mathit{L}}$. 
As an example, in this top-PAT-bot-Scatter setup, we have two transmission matrices, defined as the incident transmission matrix $\boldsymbol{\mathit{E}^i}$ and the scattered transmission matrix $\boldsymbol{\mathit{E}^s}$. Their components are $\boldsymbol{\mathit{K}^i}$, $\boldsymbol{\mathit{L}^i}$ and $\boldsymbol{\mathit{K}^s}$, $\boldsymbol{\mathit{K}^s}$, respectively. 

\begin{equation}
\begin{split}
    \boldsymbol{\mathit{E}^i} & = \boldsymbol{\mathit{L}^i}\boldsymbol{\mathit{K}^i},\\
    \boldsymbol{\mathit{E}^s} & = \boldsymbol{\mathit{L}^s}\boldsymbol{\mathit{K}^s}
\end{split}
\label{equation:total_transmission1}
\end{equation}

And the total contribution will be the sum of all individual ones, as in the last sub figure in Fig.~\ref{fig:introduction}C.

\begin{equation}
\begin{split}
    \boldsymbol{\mathit{E}} & =\boldsymbol{\mathit{E}^i} + \boldsymbol{\mathit{E}^s}
\end{split}
\label{equation:total_transmission2}
\end{equation}

Other possible setups which will be discussed in the following section. For example, if we use bot-PAT only setup (as in Fig.~\ref{fig:result}A), there will be only one incident transmission matrix.
Thus we will have $\boldsymbol{\mathit{E}} =\boldsymbol{\mathit{E}^i}$.
If we use top-PAT-bot-PAT setup (as in Fig.~\ref{fig:result}E), there will be two incident transmission matrix and two scattered transmission matrix.
The total transmission matrix will be 
$\boldsymbol{\mathit{E}} =\boldsymbol{\mathit{E}^{i,top}} + \boldsymbol{\mathit{E}^{i,bot}} + \boldsymbol{\mathit{E}^{s,top}} + \boldsymbol{\mathit{E}^{s,bot}}$.

Our approach can be used from the very basic setup to to more complex setup, without adapting complex knowledge in model-driven approaches. 
In addition, our method is able to be adapted to any acoustic holography solvers. For the comparison and convenience, we use simplified Gor’kov potential solver from \cite{Hirayama2022} in this work.
In the following to subsections, we will introduce how to obtain the transducer-to-plane matrix $\boldsymbol{\mathit{K}}$ and the plane-to-point matrix $\boldsymbol{\mathit{L}}$ individually.

\subsection*{Obtaining the transducer-to-plane matrix}

Transducer-to-plane matrices are obtained by measuring and solving linear systems.
We assume there are $T$ transducers, $V$ elements on the virtual plane and $H$ coded patterns. Then the shape of the transducer-to-plane matrix is $V \times T$. 
We use a microphone mounted on a 3D scanning system to sample the sound pressure of a element on the virtual plane as $\eta_{(vh)}~(v=1,\dots,V, h=1,\dots,H)$ while a transducer emits a Hadamard-coded pattern $\tau_{(th)}~(t=1, \dots,T, h=1,\dots,H)$.
We are targeting to solve the transducer-to-plane matrix via the linear system:

\begin{equation}
    \boldsymbol{\mathit{K}}\tau = \eta
\end{equation}

For incident matrices $\boldsymbol{\mathit{K}^i}$, we place an acoustic absorber between the microphone and the scattering object to isolate and measure the incident contribution from transducers. 
The scattered contribution is hard to be isolated directly. Therefore, after measuring the incident contribution, we remove the absorber and measure the total contribution to the virtual acoustic plane. Then we deduct the incident pressure from it to get the scattered contribution (as shown in Fig.~\ref{fig:introduction})B.
Fig.~\ref{fig:introduction}C shows matrices in the sound field. The arrow represents matrix as a linear transformation between the sound field components.
We measured both incident pressure $\eta^i$ and total pressures $\eta^t$  for each . We are trying to solve the $k$th row vector of the transducer-to-plane matrix as a stack by ordinary least square (OLS) method: 

\begin{equation}
\begin{split}
& \min_{\boldsymbol{\mathit{K}^i}} \sum_{h=1}^H \frac{1}{2} \left\| \eta^i_{(h)} - \boldsymbol{\mathit{K}^i}_{(k)} \, \tau_{(h)} \right\|^2 \\
& \min_{\boldsymbol{\mathit{K}^s}} \sum_{h=1}^H \frac{1}{2} \left\| (\eta^t_{(h)} - \eta^i_{(h)}) - \boldsymbol{\mathit{K}^s}_{(k)} \, \tau_{(h)} \right\|^2 
\end{split}
\end{equation}

We use Hadamard patterns to encode the emitted acoustic wave of the transducer array because it improves the signal-to-noise ratio (SNR) of measured result comparing to activating each transducer and measuring the pressure one-by-one (see the Extended Section \nameref{Method-ActivationValidation} and Extended Fig.~\ref{fig:validationK1}, Extended Fig.~\ref{fig:validationK2}). 
The encoded wave is inspired by the compressive sensing in light propagation through unknown conditions such as \cite{Li2021} and \cite{Zhao2024}. 
However, different from their methods, we are trying to recover a dense one-to-one transmission matrix rather than a sparse, low rank or diagonal matrix which can be solved by a undetermined system. 
In practice, we have to use same number of patterns and transducers to create a determinate system for the robust result. 

The solving of transducer-to-plane matrices is a pre-computation step, following after the measurement. In the real-time control of the acoustic holography, we only need to recalculate plane-to-point matrices in real-time.

\subsection*{Obtaining plane-to-point matrix}

We compute the plane-to-point matrices $\boldsymbol{\mathit{L}}$ using the Rayleigh–Sommerfeld diffraction formula according to the control point position.
The virtual plane can be considered as a plane aperture of in the propagation space. In this case, the sound propagation problem can be solved by the scatter theory, i.e. the Kirchoff theory of wave diffraction. 
As we expect the sound wave is able to propagate both above and below the virtual plane, regardless the inward direction, we used the Rayleigh-Sommerfeld formulation of diffraction in our problem \cite{Goodman1969}.

Noted metathetical notations of complex pressures on the virtual plane we used in this subsection and last subsection are different because they are different values gained from different stages of the transmission matrix formulation.
We assume there is a set of grids $V$ on the virtual plane and a set of control points $P$ in the valid area. Let $u_{(v)}$ be the complex pressure at the grid $v$. Let $u_{(p)}$ be the complex pressure at the point $p$. We have:

\begin{equation}
u_{(p)} = \frac{1}{j\lambda}\iint_s u_{(v)}\frac{e^{j\lambda |\vec{r_{vp}}|}}{|\vec{r_{vp}}|}\text{cos}(\vec{n}_v, \vec{r}_{vp})ds
\label{equation:rayleigh-sommerfield}
\end{equation}

In which the $s$ is the area of the grid. The $\vec{n}_{v}$ is the normal of the grid $v$. The $\vec{r}_{vp}$ is the vector between $v$ and $p$, $|\vec{r}_{vp}|$ indicating the distance in scalar. The $\lambda$ is the wavelength of the ultrasound we use. The $j$ is the imaginary number. 
The sign of the imaginary part of the coefficient indicates the direction of propagating. If it is positive, the sound propagating to the side of the virtual plane different from the inwrad wave. If it is negative, the sound propagates to the same side of inward wave. The effect of sign here is consistent with the theory of Rayleigh-Sommerfield diffraction.
Noted the angle between $\vec{n}_{v}$ and the inward sound wave direction (either from transducers or from scatter) is always smaller than $\frac{\pi}{2}$. 

In practice, we formulated the Eqn.~\ref{equation:rayleigh-sommerfield} in to two plane-to-point transmission matrices, $\boldsymbol{\mathit{L}^i}$ for direct contribution and $\boldsymbol{\mathit{L}^s}$ for scattered contribution. 
Also, in this equation the normal is not defined in a world coordinate. When we calculate incident plane-to-point matrix $\boldsymbol{\mathit{L}^i}$, the normal direction of the virtual plane is from the transducers side to the scatter side. 
For scattered plane-to-point matrix $\boldsymbol{\mathit{L}^s}$, the direction of the virtual plane normal is from the scatter side to the transducer side.

The element in the final plane-to-point transmission from virtual plane element $v$ to control point $p$ is expressed as:

\begin{equation}
l_{vp} = \frac{e^{\alpha i\lambda |\vec{r_{vp}}|}}{i \lambda |\vec{r_{vp}}|}\text{cos}(\vec{n}_v, \vec{r}_{vp})s
\end{equation}

The $\alpha$ is either positive or negative sign regarding to the inward sound direction and the propagation direction as we discussed above. The final $P \times V$ matrices $\boldsymbol{\mathit{L}^i}$ and $\boldsymbol{\mathit{L}^s}$ is filled accordingly.

\begin{figure*}[t!]
    \centering
    \includegraphics[width=0.98\textwidth]{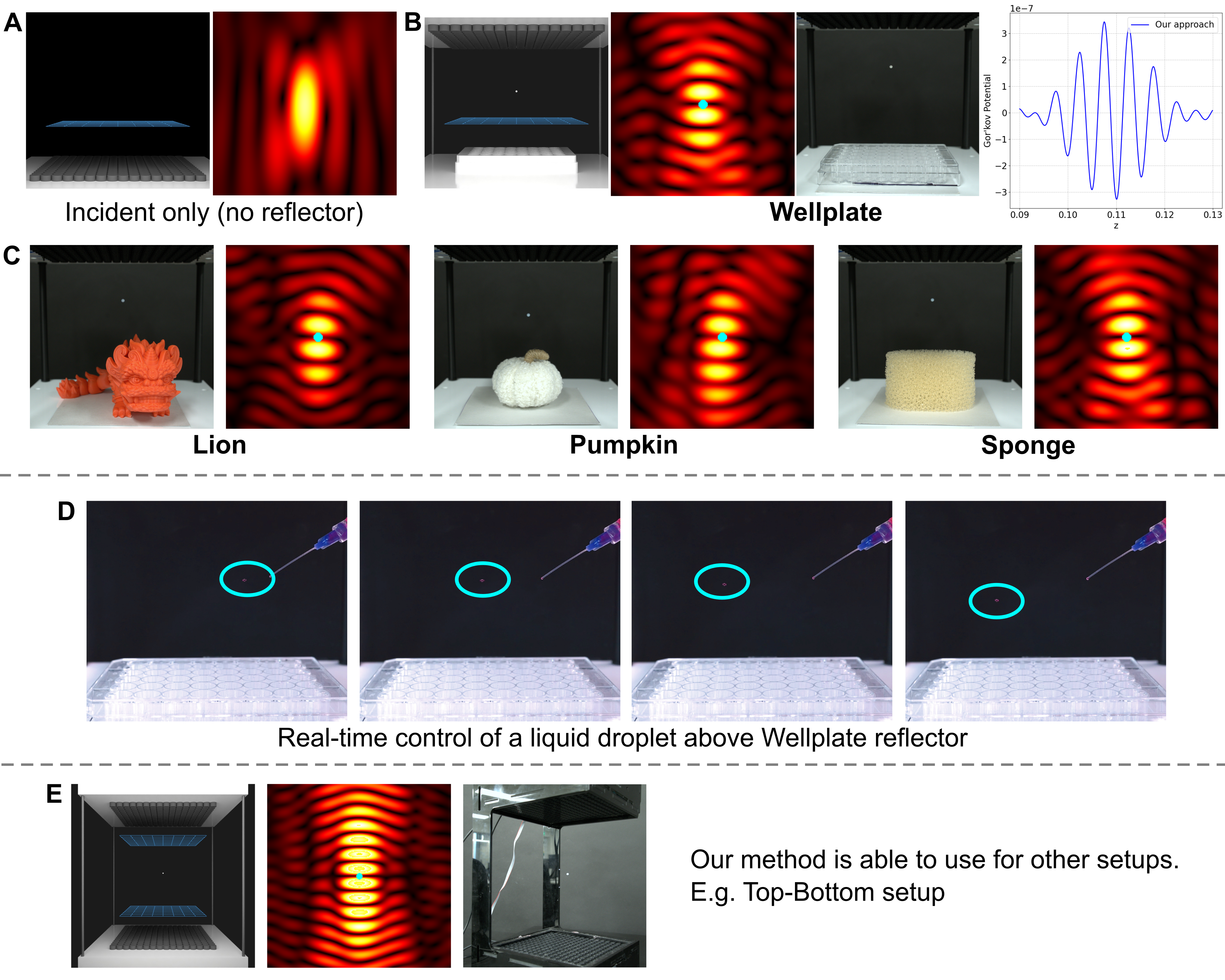}

    \caption{Main results of our measurement-driven method. (A) Left: Rendered image shows the virtual plane and position of the PAT. Right: Sound field of incident wave only. (B) Results obtained from the one PAT and one wellplate as the reflector. Left: Rendered image shows the virtual plane and PATs. Left Second: Sound field of the experiment. Right Second: Photo of levitation. Right: Simulated Gor'kov potential along the z direction of the trap. (C) Results from three additional experiments conducted under different reflectors. For each reflector Left: Photo of levitation Right: Sound field of the experiment. (D) Representative frames from a droplet handling video, demonstrating the practical users' scenarios. In the video a droplet is delivered by a syringe, levitating and sending to the target well of the wellplate. (E) Results obtained from a two PATs setup indicating that the measurement-driven method can be extended and fitted into other purposes. Left: Rendered image shows the virtual plane and PATs. Middle: Sound field of the experiment. Right: Photo of levitation}
    \label{fig:result}
\end{figure*}

\begin{figure}[t!]
    \centering
    \includegraphics[width=0.9\textwidth]{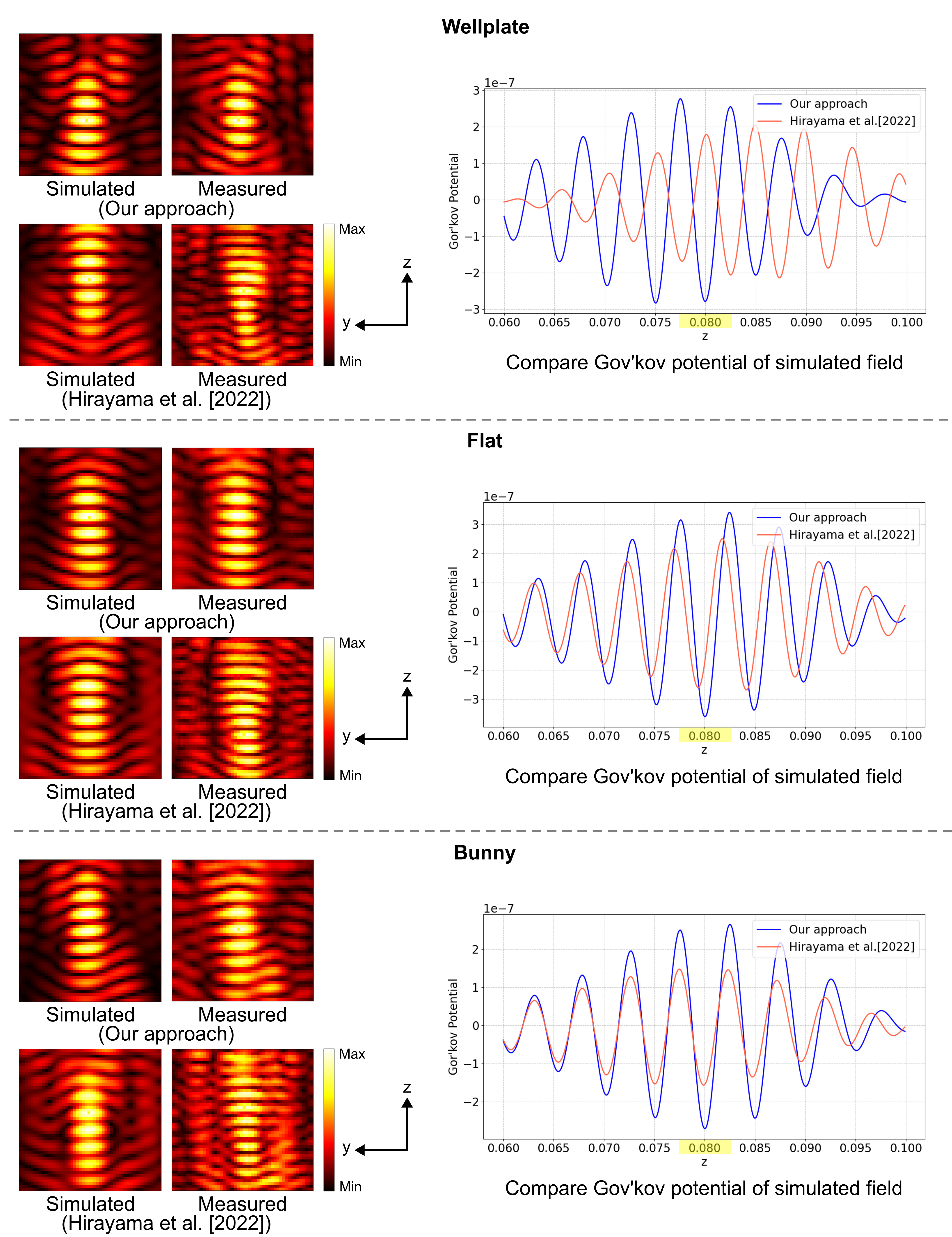}

    \caption{Comparison with the numerical model-based state-of-the-arts \cite{Hirayama2022}, part 1. We compare our proposed method and \cite{Hirayama2022} across three different reflectors. For each test case, the left column is the simulated sound field and the right column is corresponding measured sound field with calculated hologram delivered by the PAT. It shows results from our approach have better agreement between simulated and real sound field. In addition, we plot the Gor'kov potential along the z-axis (middle line of the sound field) to enable a quantitative comparison between our approach and \cite{Hirayama2022}. The trap is create at z=0.08m, which is marked as yellow in plotted diagrams. We normalize the sound amplitude to 0 to 1 and calculated the Root Mean Square (RMS) between the simulated and measured field for each example. Wellplate: RMS(our)= 0.1471; RMS(sota)= 0.1707; Flat: RMS(our)= 0.1725; RMS(sota)= 0.1749; Bunny: RMS(our)= 0.1667; RMS(sota)= 0.1880.}
    \vspace*{10cm}
    \label{fig:comparison1}
\end{figure}

\section*{Results}

In this section, we demonstrate our method with various setups as in Fig.~\ref{fig:result}a to show the ability of generalisation. We tested our methods from the most basic setup to the multiple PATs setup to prove the ability of generalization we mentioned in the last section. 

\subsection*{Create Focals with Incident Transmission Matrix}
We first demonstrate the correctness of our measurement-driven incident transmission matrix. 
In Fig.~\ref{fig:result}A, we create a focal point in a bot-PAT only setup with our approach.
In the real application of acoustic levitation, the hardware error may cause phase shift for individual transducer on the PAT even they are driven with the same signals.
Model-driven approach assumes all the transducers are ideal under the given signal, which may fail to reflect the real situation compared to measurement-driven approach.

\subsection*{Levitation in the Presence of Unknown Scatters}

While previous result showed that our incident transmission matrix reconstructed by measurement can generate focal points as desired, the ultimate goal is to enable stable levitation and manipulation in environments where scattering objects are unknown and cannot be easily modelled. 
Such conditions are common in practical scenarios, for example, droplet handling above well plates or near irregular labware, or levitating above real world objects crafted by multiple materials and with complex structures for Mixed-Reality applications.
In Fig.~\ref{fig:result}B, Fig.~\ref{fig:result}C and Fig.~\ref{fig:result}C, we extend the bot-PAT only setup to a top-PAT-bot-Scatter setup, which is a common setup in the real acoustic manipulating. 
In this setup the incident acoustic wave is not the only component. The scattered wave generated by the scatter should also be counted. 

In Fig.~\ref{fig:result}B, we demonstrate our approach with a well plate with 48 wells as the scatter. 
The well plate is a typical laboratory tools used for testing, storing or even cell treating in many discipline. 
We choose to use a well plate in our example due to two reasons. 
First, the well plate is widely used in our target applications. Thus successfully acoustic manipulating over a well plate is essential to prove the ability of our approach.
Second, plenty of small holes on the well plate make it a complex structure, which is hard to modelled as a 3D shape. Even we can model the well plate precisely, the model-driven method may not be able to manipulate with the well plate as a scatter.  
We create a initial trap at $z=0.11$ (in meter) in Fig.~\ref{fig:result}B and levitate a small particle. The particle can be smoothly moved around in real time over a well plate.
We also calculated the Gor'kov potential along the vertical line trap locating. It shows the Gor'kov potential has smallest value at the trap position, which supports our method is theoretically correct.

In Fig.~\ref{fig:result}C, we show the levitation and manipulation with another three complex scattering objects. The acoustic holograms for creating traps is calculated by simplified Gor'kov potential solver \cite{Hirayama2022} with transmission matrix obtained from our measurement-based approach. 
The result shows that our measurement-driven transmission matrix works well on various and complex scatters.
The first scatter is a 3D-printed lion model with movable joints. The movable joints of the scatter create many empty tunnels inside the model, thus make it difficult to use with numerical-based approach. 
The second scatter is a soft-toy pumpkin made with both hard (the stem) and soft (the body) materials. Our method having advantages when works with multi-material scattering objects because there is no significant change on our pipeline. However, the numerical-based approach may need to adjust the input parameters or even equations in this situation.
The third scatter is a wash-up sponge. The loose structure of this scatter allows it to absorb part of the acoustic wave. We use this scatter to indicate that our approach still works if part of the wave is missed. Because our approach works on recover the sound field by real measured values rather than pure calculation.

In Fig.~\ref{fig:result}D, we further demonstrate the ability of our method to handle droplets in real time by showing frames from an experiment video.
Moving a liquid droplet from the injector to the target well is a real-world scenario for using acoustic manipulating over a well plate. 
Compared to the result we showed in Fig.~\ref{fig:result}B, this case is more complex because the droplet are difficult to handle accurately with its surface tension and deformation. Thus the droplet handling over a well plate is usually failed in the previous works.
This demonstration shows we can levitate and move small liquid droplet by real-time control, further than manipulate solid particles or levitate small objects statically.

\subsection*{Levitation with Multiple Sound Source and Scattering}

In Fig.~\ref{fig:result}E, we further extend the setup to a top-PAT-bot-PAT design to show the flexibility of our approach.  
Noted comparing to numerical-based approach, the advantage of our approach is that the scattered acoustic wave from each other PAT is included. 
Thus our transmission matrix includes two incident matrices and two scattered matrices.
The model-base approach usually simplifies the top-bot setup with incident wave only. 
However, in the real experiment, the reflection from bottom PAT to top one and from top PAT to bottom one still counts for precisely manipulation.

\subsection*{Comparison with previous work}

To verify the capability of our measurement-based model, we compare our approach for the top-PAT-bot-Scatter setup of PAT and scatters with the state-of-the-arts \cite{Hirayama2022}.
We choose to compare the top-PAT-bot-Scatter model because this setup includes factors representing both hardware and environmental influence the performance of the transmission matrix.
%

First, We compared the quality of reconstructed total transmission matrix $\boldsymbol{\mathit{E}}$ of two methods: 
(1) numerical model-driven approach in \cite{Hirayama2022} (BEM method), 
(2) our measurement-driven approach. 
We used both transmission matrices from method(1) and method(2) to generate two holographs for creating a trap at $(0, 0, 0.08)$ ($x$, $y$, $z$ respectively in meter) in the test volume with a real levitation system. 
We recorded holographs from each methods. And we measured the sound pressure on the test plane as the ground truth by a microphone. We marked these figures as 'Measured'. 
We then used holographs and a transmission matrix to calculate theoretical sound pressures on the test plane, marked as 'Simulated'.
Noted to make the theoretical result comparable, we used a same transmission matrix (from method(2) in the implementation) to calculate the 'Simulated' results.

Experiments used a 16×16 PAT ($T$=256) and three scattering objects: a well plate, a flat scatter, a 3D-printed bunny model (all with known geometries).
Our virtual plane had 30×30 elements in a size of 0.12 m$^2$ square parallel to the PAT. ($V$=900, see the section \textit{\nameref{Method-MeasurementDetails}} and section \textit{\nameref{Method-VirtualPlaneDesign}} for more details).


Fig.~\ref{fig:comparison1} shows the simulated $x=0$ plane and of the test volume of each scattering object and the plot of Gor'kov potential along the z aixs where traps locate. 
We also calculated the root mean square errors (RMSE) of each method against ground truth. 
While methods(1) requires no measurements but hardware and environmental parameters as input, it exhibits large RMSE due to unmodeled hardware imperfections and scattering.
The simulation from our method achieves accuracy close to the ground truth, indicating our reconstructed total transmission matrix is closer to the real transmission condition. 
Our method helps overcome error caused by imperfect input parameters of real-world setups.

\section*{Discussion}

In this work, we introduced a measurement-driven method to generate acoustic holography. 
By constructing a reusable, setup-dependent transmission matrix from a single measurement, the approach introduces the influence caused by practical factors, such as experimental environments and hardware error, into the levitation system. 
Compared to the previous model-driven works, holographs from our method can improves agreement between simulated and measured complex pressure fields, 
enable stable levitation and manipulation near complex scattering surfaces such as a well plate, as well as near irregular or multi-material objects that are difficult to model explicitly.
In addition, our method does not reply on the hardware and environment parameters, which improves the adaptability to the exterior factors.
%


Although our method can achieve real time acoustic holography control once the measurement and pre-computation accomplished, the result transducer-to-plane transmission matrix is tied to a fixed measured configuration and limits use in scenes with moving or deforming scatterers.
This feature limits the flexility of introducing new scatters to the current system without extra effort. 
The other limitation of this approach is the time of taking the measurement. 
Future work should therefore focus on reducing the time and amount of measurement by down sampling, through more efficient acquisition strategies and integrate various kind of sensors besides microphones in our measurement procedure.
Together, these directions can strengthen the framework for adaptive, application-ready acoustic manipulation in realistic and evolving environments.
%


This work opens a new operational regime for acoustic levitation by enabling reliable manipulation in environments where surrounding structures are not avoided, but incorporated into the behaviour of the system as a measurement step.
By providing a setup-dependent matrix that remains effective near structured boundaries, it makes acoustic control feasible in settings central to practical use, including droplet-based biochemical assays, lab-on-a-chip operations, and contactless transfer in sterile environments. 
The method supports real-time, user-defined manipulation in acoustically complex environments, opening the way to flexible and adaptive contactless handling workflows that would be difficult to realise with model-driven levitation algorithms. More broadly, the ability to maintain controllable manipulation near labware and other complex surfaces opens new opportunities for scalable contactless liquid and particle handling, deployable mixed-reality interfaces, and emerging manufacturing and food-processing applications.

\printbibliography 

\section*{Methods}

\subsection*{Experiment Details}
\label{Method-ExperimentDetails}

Our experiments were performed on PATs with 16x16 Murata MA40S4S transducers with 40 kHz frequency and 1 cm diameter (about 1.2 wavelength).
In the experiment with scatters (Fig.~\ref{fig:result}, first row), we placed a single PAT (ID = 87) 151 mm above a acrylic base plane of scattering objects, facing downwards and parallel to the base plane. The center of the base plane is align with the center of PAT in the vertical ($z$-axis) direction.
In the experiment with double PATs ( Fig.~\ref{fig:result}, second row), we placed two PATs (ID = 999, 1000) opposite to each other vertically. The distance between two PATs was 234 mm. The center of two PATs are align with each other in the vertical ($z$-axis) direction.
In the experiment of creating focal points (Fig.~\ref{fig:result}, third row), we placed a single PAT facing upward.
We use 20V peak-to-peak voltage to drive transducers in single PAT experiments and 12V in the double PATs experiment.
A Waveshare CoreEP4CE10 field-programmable gate array (FPGA) board was used to receive phase and amplitude updates from the CPU using a USB FT245 Asynchronous FIFO Interface.

Our algorithm was implemented in C++ with OpenCL for parallel computation. We used C++ library Eigen 3.4.0 in the pre-computation for solving transducer-to-plane matrix. 
All of experiments was run on an Alienware m16 R2 laptop with 32 GB of RAM, an Intel Core Ultra7 processor and a NVIDIA GeForce RTX 4060 laptop GPU.

\subsection*{Measurement Details}
\label{Method-MeasurementDetails}

We designed two groups of activation patterns for measurement. For the first group,
we totally delivered 256 patterns based on a Hadamard matrix to PAT. Once the pattern changed, we measured the complex pressure of each grid on the virtual plane. The total measurement time for a setup was about 129 minutes.
For the second group, we simply activated each transducer one-by-one in the order of transducer ID sequence. For each activated transducer we measured the complex pressure of each grid on the virtual plane. The total measurement time was also 129 minutes. This group is used to verify the effectiveness of Hadamard pattern in the section \textit{\nameref{Method-ActivationValidation}} and supplement materials.

We used a calibrated Brüel \& Kjær 4138-A-015 microphone connected to a PicoScope 4262 oscilloscope in all the measurements. The PicoScope SDK was used to retrieve the data captured by the microphone.

In all of measurements, we used a square virtual plane parallel to the PAT and the base plane of scattering object. The side length of the virtual plane is 120 mm. 
The virtual plane was discretized into 900 grids (each grid was 4 mm x 4 mm). We used 4 mm as the side length of each grid because it was about half wavelength. The effect of virtual plane size and resolution is discussed in the section \textit{\nameref{Method-VirtualPlaneDesign}}.
Noted the center of the virtual plane is align with the center of PAT in the vertical ($z$-axis) direction.

In PAT-scatter (Fig.~\ref{fig:result}, first row) and single PAT only (Fig.~\ref{fig:result}, third row) measurement, we measured the virtual plane locating 60 mm away from the PAT. 
We first fixed the PAT on the top of the base plane (as described in the section \textit{\nameref{Method-ExperimentDetails}}).
Then we placed a acoustic absorb foam (approximated absorb rate = 1) between the base plane of scattering objects and virtual plane to isolate the direct acoustic wave for single PAT only measurement. 
For PAT-scatter measurement, we used the base plane and five other scattering objects (Bunny, Sponge, Pumpkin, Lion, Well plate) as reflectors. 
We placed each of the five scattering objects at the center of the base plane and did the measurement.
In PAT-PAT measurement, we fixed the two PATs oppositely (as described in the section \textit{\nameref{Method-ExperimentDetails}}). Then we measured two virtual planes. Each was located 54 mm from its corresponding PAT.

\subsection*{Validation of Activation Patterns}
\label{Method-TransducerToPlaneConstruction}
\label{Method-ActivationValidation}
Hadamard pattern is originally used in image coding applications \cite{Pratt1969}. For acoustic sensing, it is majorly used to enhance the SNR \cite{Gholampour2024}. \cite{Zhang2017} also indicates the Hadamard pattern having advantages compared to other patterns for improving SNR.
We created a 256$x$256 Hadamard based and use each row as a unique pattern. We mapped the row to transducers one-by-one in the order of transducer index.

As mentioned in the section \textit{\nameref{Method-MeasurementDetails}}, we designed two groups of activation patterns. In theory, activating each transducer one-by-one and capturing the corresponding pressure on the virtual plane is another direct method to obtain the transducer-to-plane matrix. 
However, in the real world, the pressure created by a single transducer is low even the transducer is operating at the full capability. The environmental noise introduced error to the one-by-one activation measurement. That is the motivation of usage of Hadamard pattern coding activation as we discussed in the section \textit{\nameref{Method-TransducerToPlaneConstruction}}.
In Extended Fig.~\ref{fig:validationK1}, we validate our method is theoretically correct by comparing with the one-by-one activation result in simulation.

We use two test activation patterns at transducers, Uniform and Random in this simulation. The Uniform has equal amplitudes and phases across all transducers. Amplitudes and phases of transducers in Random are generated randomly. 
Then we used a numerical-based model to simulate amplitudes and phase of the virtual plane produced by the two test activation patterns, representing the ground truth. We used the same model to simulate the process of measurement and solve the transducer-to-plane matrix accordingly. 
Noted different from the Hadamard pattern coded transducer-to-plane matrix, the matrix from one-by-one activation does not need to solve the ordinary linear system. The complex pressure taken on a single virtual position is already the corresponding element in the matrix mapping from each transducer to this virtual position.
The result in Extended Fig.~\ref{fig:validationK1} shows that our method is theoretically correct as it produces the result as same as which from one-by-one activation.

We also validate our activation pattern in the real measurement. In Extended Fig.~\ref{fig:validationK2}, we compared the result from coded activation and one-by-one activation within a top-PAT-bot-Reflector setup. 
For each test pattern, we takes six batches of measurement in this experiment, two for solving incident and scattered transducer-to-plane matrices with coded activation, two for getting incident and scattered matrices with one-by-one activation, and real incident and scattered complex pressure on the virtual plane.
The comparison shows that transmission matrix from Hadamard pattern activation can simulate more accurate result than the one-by-one activation in real experiment, especially for the scattered part.

\subsection*{Validation of Plane-to-Point Propagation Matrix}

We verify our plane-to-point transmission matrix $\boldsymbol{\mathit{L}}$ in Extended Fig.~\ref{fig:validationL}.To verify our plane-to-point transmission matrix, we did an extra measurement in PAT-scatter setup with the base plane as the reflector. 
We use two test patterns Uniform and Random as in the validation of transducer-to-plane matrix. In this validation, we first propagate with numerical method (piston model) from transducer to virtual plane $P_1$, which is 6cm in front of the PAT. We use the field at virtual plane as start point. 
Then we propagate with numerical method (piston model) from transducer to another plane $P_2$, which is 3cm behind the virtual plane, i.e. 3cm in front of the PAT. We use the field at 3cm as the ground truth.
Finally, we use our plane-to-point matrix from Rayleigh-Sommerfeld diffraction equation to propagate from $P_1$ to $P_2$. The field is remarked as 'Simulated' in Extended Fig.~\ref{fig:validationL}. 
We applied the above process for both amplitude and phase for Uniform and Random pattern.
The result shows that the value simulated by our plane-to-point transmission matrix based on the Rayleigh-Sommerfeld diffraction equation is very close to the ground truth generated by piston model, indicating our propagation method is correct.

\subsection*{Virtual Plane Design}
\label{Method-VirtualPlaneDesign}

We found that the size and discretized resolution of virtual plane influences the quality of final acoustic holography.
In Extended Fig.\ref{fig:vpResolution}, we used the approach from \cite{Hirayama2022} to simulate the virtual plane, visualizing the corresponding sound field and approximated the measurement time in reality.
The experiment shows that when the size of the virtual plane is fixed, the more grids we have, the better holography quality we get. 
When the size of grid is fixed, the larger virtual plane size slightly improves the holography quality while dramatically increases the measurement time.
Therefore, we used virtual plane with 120 mm side length and 900 grids in our experiment as it balanced the time consumption of measurement and the quality of result.

\cite{Kozuka2008} mentioned that the multiple reflection existing in the experiment of standing wave even it is ignored in the computation. 
In our experiment, we chose the distance between the virtual plane and PAT based on the \cite{Kozuka2008}, positions of scattering objects and the capability of microphone and CNC machine. 
If the virtual plane is too close to the PAT, the multiple reflection and harmonic effect may bring extra noise to the microphone and decrease the accuracy of the transmission matrix.

Usually only one single virtual plane will be captured in the sound field in our approach. However, we can propagate the measured virtual plane to other one to gain more flexibility.
In Extended Fig.\ref{fig:vpPropagation}, we used the Rayleigh-Sommerfeld diffraction equation to propagate the primary virtual plane (simulated by \cite{Hirayama2022}) to another planes above or below the primary height. 
The propagated virtual plane can still be used to calculate the transducer-to-plane transmission matrix and generate a fair holography.



\paragraph{Acknowledgment}
This work was supported by the UKRI Frontier Research Guarantee grant (EP/X019519/1).

\paragraph{Author contribution} F.H. and R.H conceived the idea. F.H. implemented codes, systems and experiments with the help from H.C. F.H. and H.C. collected the data. F.H. wrote the first draft of the paper. All the authors contributed equally to the final draft of the paper. 

\paragraph{Competing statements} The authors declare no competing interests.


\clearpage
\begin{extfigure}[t]
    \centering
    \includegraphics[width=0.95\textwidth]{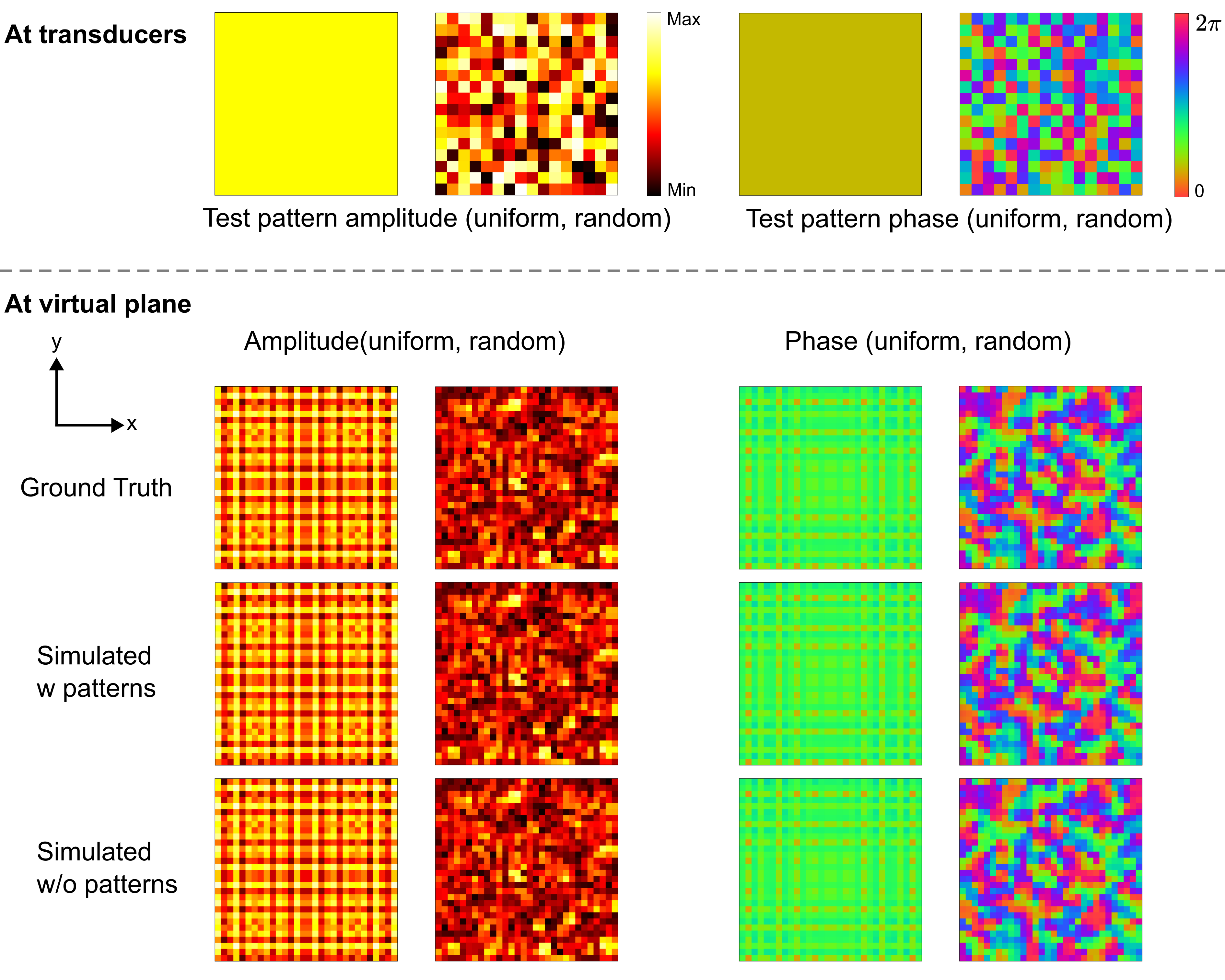}

    \captionsetup{type=extfig}
    \caption{Measurement based transducer-to-plane transmission matrix validation. We validate our transducer-to-plane transmission matrix in simulation with two different test holograms. (A) From left to right, amplitude of Uniform and Random test hologram emitted by transducers, phase of Uniform and Random test hologram emitted by transducers. All images are 16x16 pixels. Each pixel represents a transducer. (B) Corresponding sound field at virtual plane, 6cm in front of the PAT. The first row is the result calculated by piston model. The second row is calculated by a transmission matrix based on Hadamard pattern. The third row is calculated by a matrix based on one-by-one activation. Transmission matrix of Hadamard patterns and one-by-one activation are from simulated measurement.}
    \vspace*{10cm}
    \label{fig:validationK1}
\end{extfigure}
\begin{extfigure}[t]
    \centering
    \includegraphics[width=0.99\textwidth]{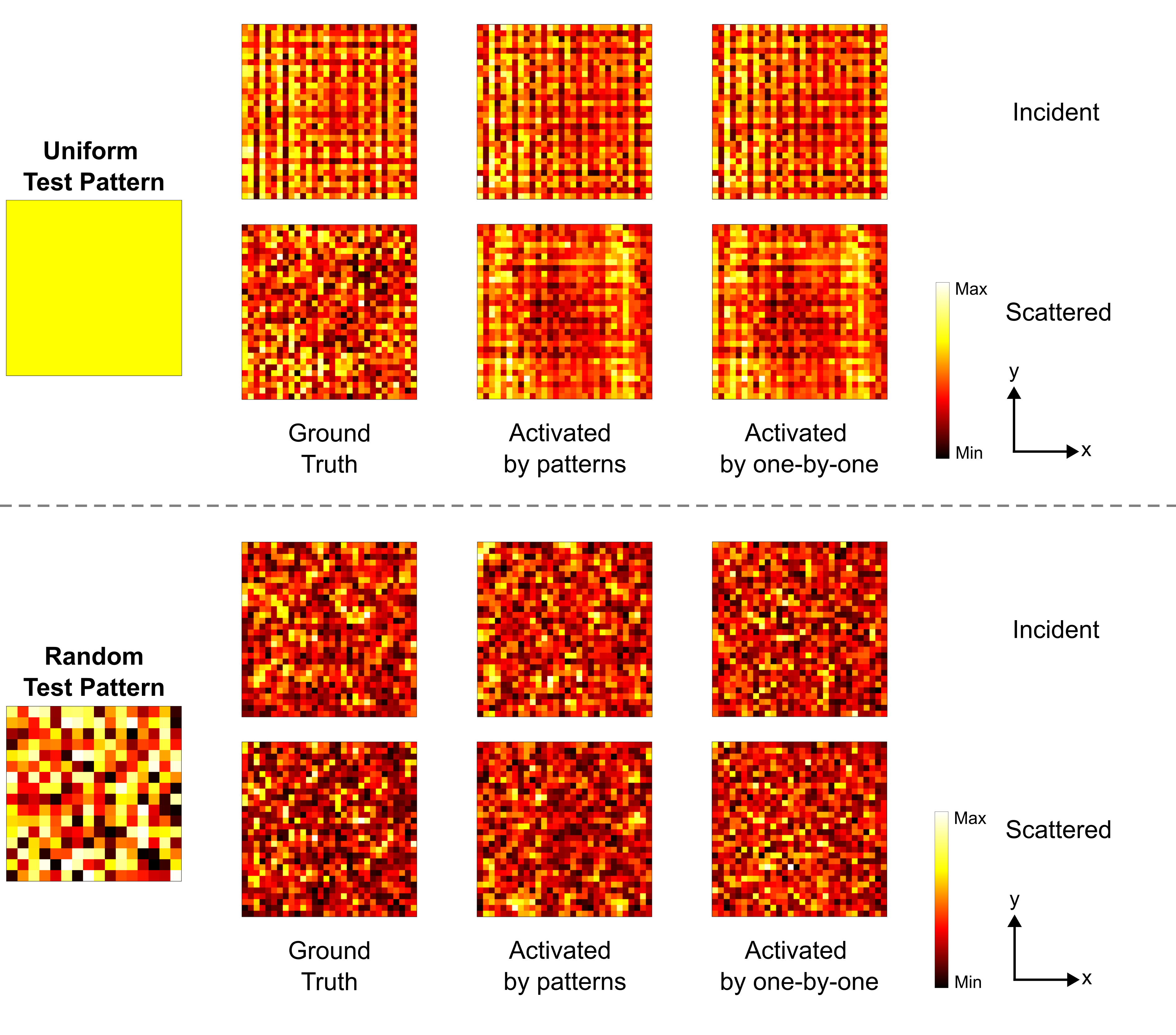}

    \captionsetup{type=extfig}
    \caption{Validate the Hadamard pattern-based activation and one-by-one activation in experiment. First we got the real transmission matrices from measurement with Hadamard pattern-based activation and one-by-one activation respectively. Then we activated the PAT with Uniform and Random test pattern, measuring the ground truth field on the target plane. Finally we used transmission matrices to compute the field on the target plane and compared with ground truth ones. We also calculated the Root Mean Square (RMS) between the computed field and ground truth. It shows that results of incident wave field from pattern activation and one-by-one activation are compatible. When it comes the scattered field, results from pattern activation show better accuracy. RMS numbers are listed below. Uniform Test Pattern: Incident, RMS(pattern, GT) = 336.299, RMS(one-by-one, GT) = 334.683. Reflected: RMS(pattern, GT) = 913.90, RMS(one-by-one, GT) = 1872.08. Random Test Pattern: Incident, RMS(pattern, GT) = 1105.73, RMS(one-by-one, GT) = 1245.92. Random: RMS(pattern, GT) = 339.69, RMS(one-by-one, GT) = 507.67.}
    \vspace*{10cm}
    \label{fig:validationK2}
\end{extfigure}
\begin{extfigure}[t]
    \centering
    \includegraphics[width=0.95\textwidth]{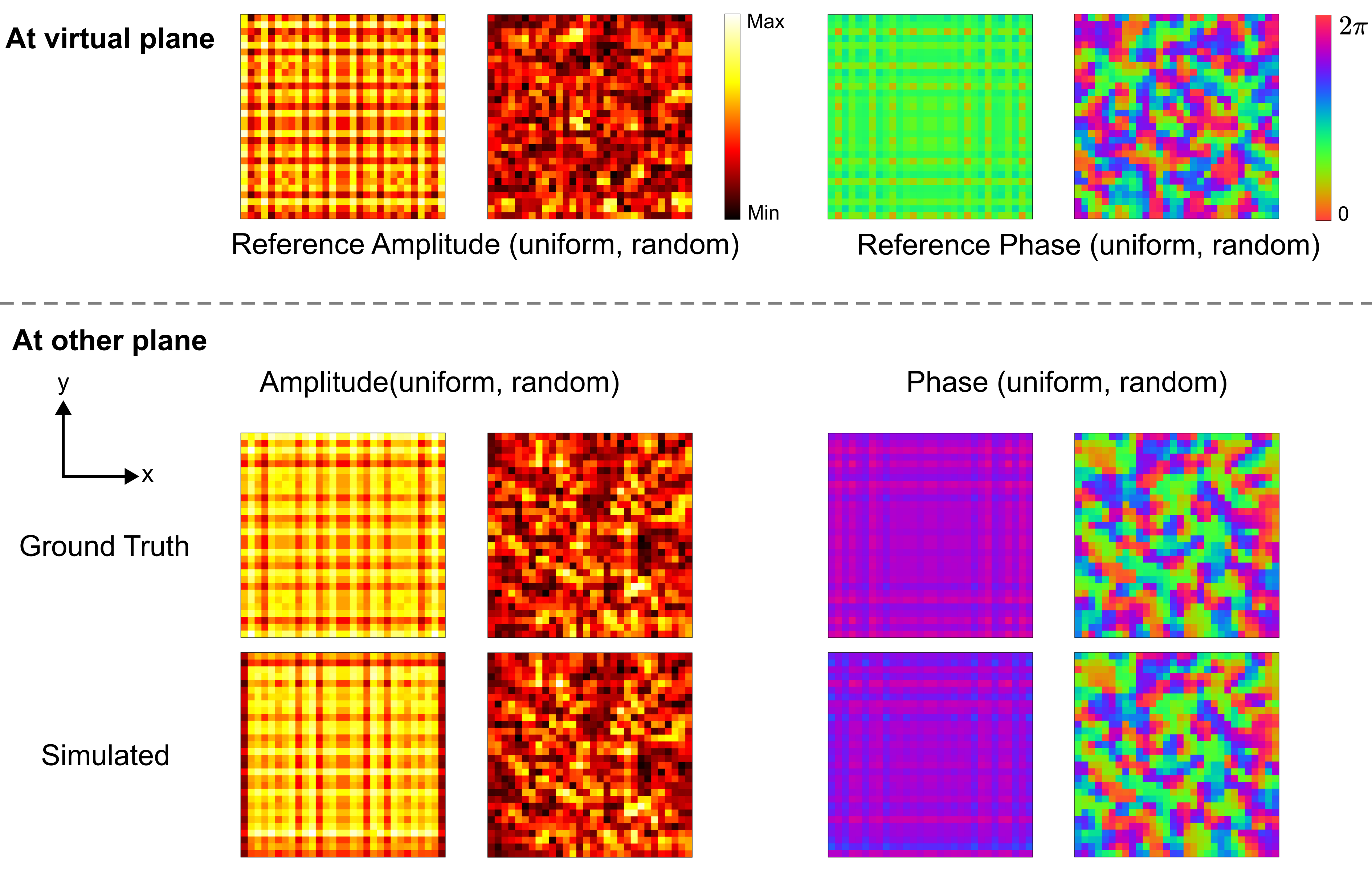}

    \captionsetup{type=extfig}
    \caption{Plane-to-point transmission matrix validation. We validate our plane-to-point transmission matrix with test holograms Uniform and Random used in Fig~\ref{fig:validationK1}. (A) Initial sound field at the virtual plane. From left to right, amplitude at virtual plane generated from Uniform and Random test holograms, phase at virtual plane generated from Uniform and Random test holograms. (B) Corresponding sound field at another virtual plane, 3cm above the initial virtual plane and parallel to it.The first row is the result calculated from the PAT by piston model. The second row is propagated from the inital virtual plane with our plane-to-point matrix.}
    \vspace*{10cm}
    \label{fig:validationL}
\end{extfigure}
\begin{extfigure}[t]
    \centering
    \includegraphics[width=0.95\textwidth]{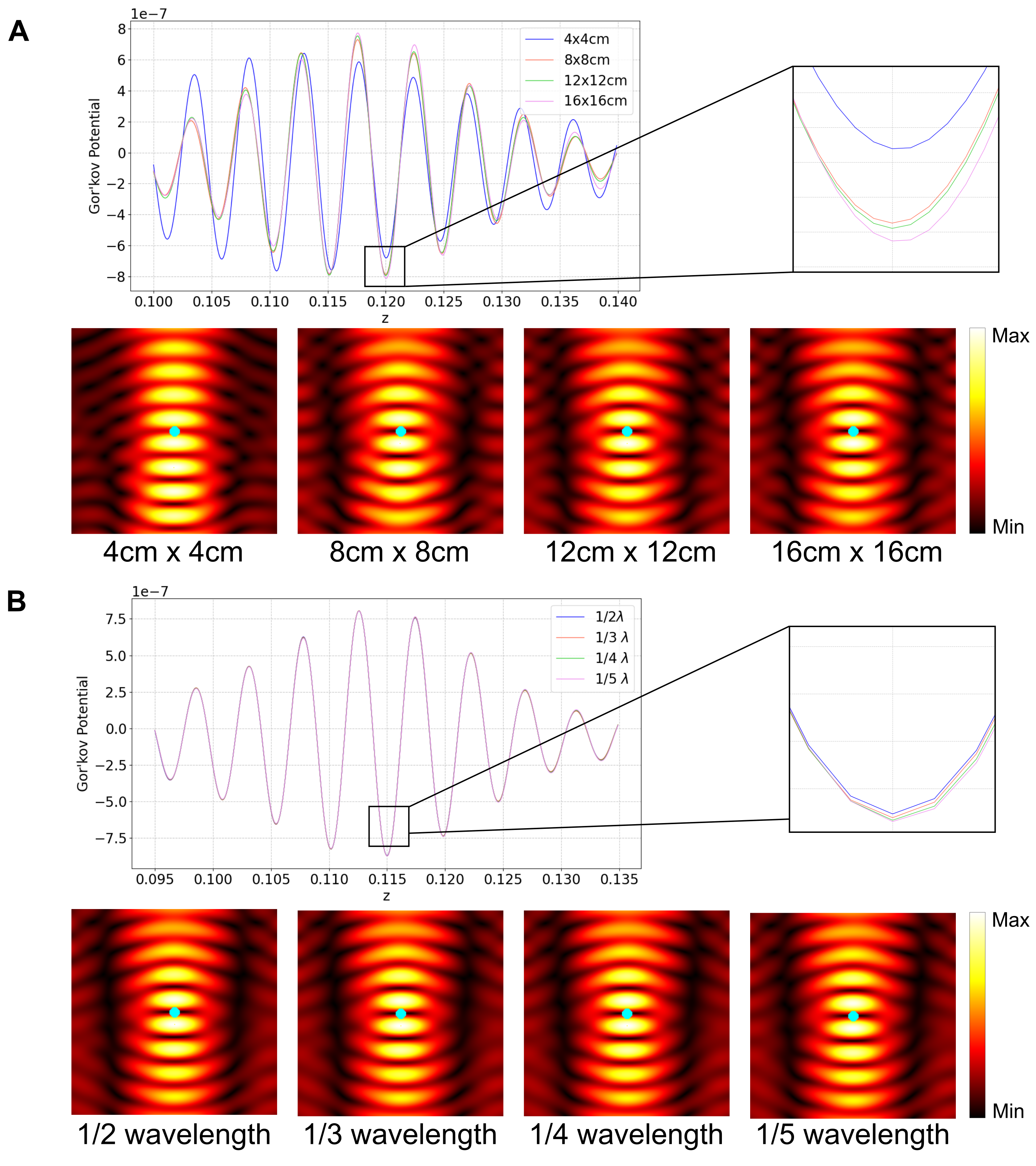}

    \captionsetup{type=extfig}
    \caption{We test the effect from the resolution of the virtual plane in this experiment. (A) We fix the side length of each virtual pixel as $1/2 \lambda$, compare the Gor'kov potential of the target position from different sizes of virtual planes. We find larger virtual plane size (i.e. more pixels in the virtual plane area) improves the Gor'kov potential of the target trap. The result is intuitive because larger virtual plane size can cover more information in the transmission space. To balance the computation time and the trap quality, we finally use 12cm x 12cm in all of our experiments. (B) We fix the size of the virtual plane as 12cm x 12cm, compare the Gor'kov potential of the target position from different side length of the virtual pixel. Although we find the smaller side length towards smaller Gor'kov potential, the improvement on the final acoustic trap is tiny compared to the disadvantage caused by increased computation time. We choose to use $1/2 \lambda$ in all of our experiments.}
    \vspace*{10cm}
    \label{fig:vpResolution}
\end{extfigure}
\begin{extfigure}[t]
    
    \includegraphics[width=0.99\textwidth]{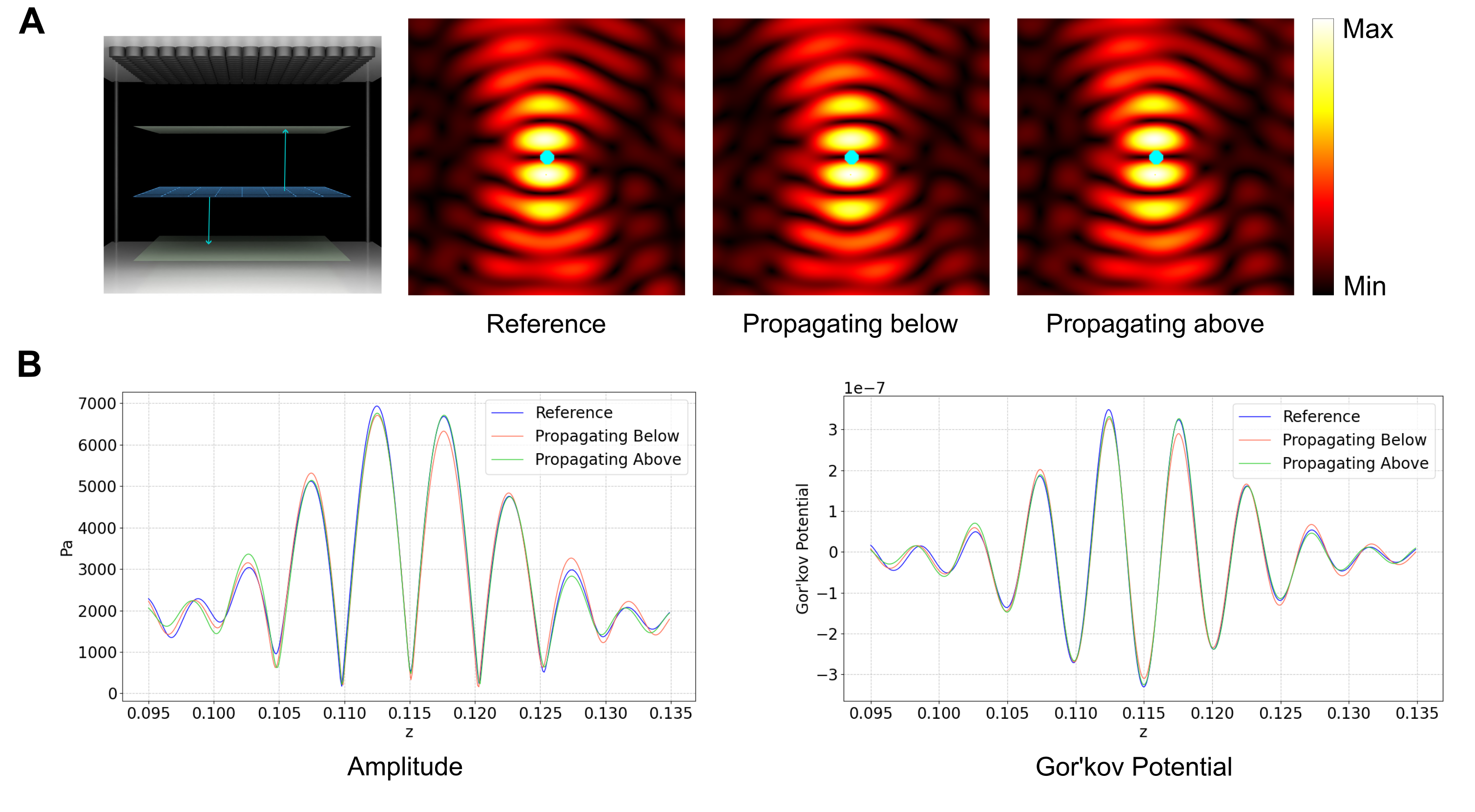}

    \captionsetup{type=extfig}
    \caption{Our measured virtual plane can be propagated to the virtual plane in another position parallel to the original one. The propagated virtual plane can also create trap in the original target position. Traps created by propagated virtual planes have slightly different amplitude and Gor'kov potential with the original one, but they are still in acceptable quality. This experiment demonstrates the flexibility of our measurement-driven approach. (A) Left: 3D rendered diagram shows the original measured virtual plane (in blue) and propagated virtual planes (in light green). Right: Sound fields around a target trap at $z=0.115m$, created with different virtual planes. (B) Comparison of amplitudes and Gor'kov potentials in the target field created by different virtual planes.}
    \vspace*{10cm}
    \label{fig:vpPropagation}
\end{extfigure}

\end{document}